\documentclass[journal]{IEEEtran}
\usepackage{amsmath,amsfonts}
\usepackage{algorithmic}
\usepackage{algorithm}
\usepackage{array}
\usepackage[caption=false,font=normalsize,labelfont=sf,textfont=sf]{subfig}
\usepackage{textcomp}
\usepackage{stfloats}
\usepackage{url}
\usepackage{verbatim}
\usepackage{graphicx}
\usepackage{cite}
\usepackage{siunitx}
\usepackage{tikz}
\newcommand{\ket}[1]{\lvert #1\rangle}

\newcommand{\D}{\mathcal{D}}
\newcommand{\Tone}{T_1}
\newcommand{\Ttwo}{T_2}

\newcommand{\tg}{t_g}
\newcommand{\tm}{t_m}
\newcommand{\eud}{\varepsilon_{1\to 0}}
\newcommand{\edu}{\varepsilon_{0\to 1}}
\newcommand{\rsx}{r}

\begin{document}

\title{Hybrid Quantum and Chaotic Cryptographic Random Number Generator: KURNAZ-32}

\author{Hakan \"{O}. G\"{u}neyi, O. Bar{\i}\c{s} Malc{\i}o\u{g}lu, and M. Bilge Demirk\"{o}z%
\thanks{Hakan \"{O}. G\"{u}neyi is with the Research and Application Center for Space and Accelerating Technologies (METU \.{I}VMER), Middle East Technical University (METU), 06800 Ankara, T\"{u}rkiye (ORCID: 0009-0001-8997-7453).}%
\thanks{O. Bar{\i}\c{s} Malc{\i}o\u{g}lu is with the Department of Physics and METU \.{I}VMER, Middle East Technical University (METU), 06800 Ankara, T\"{u}rkiye (ORCID: 0000-0003-4018-8557).}%
\thanks{M. Bilge Demirk\"{o}z is with the Department of Physics and METU \.{I}VMER, Middle East Technical University (METU), 06800 Ankara, T\"{u}rkiye (ORCID: 0000-0001-7171-5976).}%
}

\maketitle

\begin{abstract}
Quantum Random Number Generators (QRNGs) provide physical unpredictability and true randomness; in this study, we took measurements of uniform superposition states on Quantum Processing Units (QPUs) to generate quantum seeds. However, QPUs face hardware restrictions, such as decoherence, one- and two-qubit gate errors, and readout errors, that degrade quantum behavior in the Noisy Intermediate-Scale Quantum (NISQ) era. Conversely, chaotic systems are deterministic sources that offer rapid statistical mixing but lose physical unpredictability if initial conditions are known. To resolve both limitations simultaneously, this paper presents a quantum--chaotic hybrid framework, KURNAZ-32, on an IBM heavy-hex processor. The quantum circuit consists of eight physically connected Hadamard--Controlled-NOT (CNOT) pairs, each separated by at least one passive qubit. This study is part of a broader project and the CNOT gate measurements belong to another experiment on the same circuit. To avoid additional quantum measurement costs, CNOT measurements are included in the circuit but excluded in this paper. These seed chunks were then fed into a 4D chaotic map, expanding each $1\,\mathrm{MiB}$ stream to $32\,\mathrm{MiB}$. Evaluations were conducted via NIST SP~800-90B for independent and identically distributed (IID)/non-IID track decision and entropy estimation, and NIST SP~800-22 Rev.~1a for statistical randomness. Raw data were shown to be non-IID in two of the four samples with a Min-Entropy estimate sample mean of 7.3396 bits/byte (worst-case 7.3301 bits/byte). After the chaotic layer, the data passed IID tests in 125/128 chunks and achieved a Most Common Value estimate sample mean of 7.8811 bits/byte, a sufficient estimate for IID sources, providing high-entropy IID random numbers.
\end{abstract}


\section{Introduction}
\IEEEPARstart{R}{andom} number generation with a high unpredictability level lies at the core of modern information security in the Quantum--AI era, especially in this century when quantum computing techniques~\cite{ref1} and artificial intelligence capabilities~\cite{ref2} started to threaten the security of well-known cryptographic constructions in classical computation. All data types, such as data at rest and data in transit, now require secure keys generated by high-throughput RNGs to meet current and expected future cryptographic needs. To fill this gap, achieving both true unpredictability and high cryptographic throughput remains a central engineering research topic. 

Quantum Random Number Generators (QRNGs) produce random sequences based on true random quantum behaviors~\cite{ref3}.  Deterministic chaotic maps, on the other hand, offer rapid nonlinearity and large-volume bit generation~\cite{ref4}. This motivated us to construct a quantum--chaotic hybrid RNG KURNAZ-32 which utilizes quantum seeds for a chaotic system to generate secure random numbers with a high production rate under the limitations of cloud accessibility of Quantum Processing Units (QPUs). 

The remainder of this paper is organized as follows. Sec.~\ref{sec:intro_qrng}--\ref{sec:intro_nist} cover the background on QRNGs, NISQ transmon noise, deterministic chaos, and the NIST validation framework. Sec.~\ref{sec:methodology} details the quantum and chaotic layers, Sec.~\ref{sec:res_chaos} presents the experimental evaluations and hardware metrics, and Sec.~\ref{sec:conclusion} concludes the paper.
\subsection{Cryptographic Randomness and Quantum Random Number Generators (QRNGs)}
\label{sec:intro_qrng}

Symmetric ciphers, public-key algorithms, digital signature schemes, and post-quantum key-encapsulation mechanisms depend on a special input, called a secret key, that should not be guessed in polynomial time by third parties~\cite{ref5}. If an adversary can predict or reconstruct the output of an RNG, even mathematically unbroken cryptographic schemes can fail since the key is the only component that the security should rely on. Classical Pseudorandom Number Generators (PRNGs) produce random numbers from seeds through deterministic arithmetic; although they are generally faster than physical sources, they are fundamentally algorithmic and vulnerable if their internal state or seed is leaked~\cite{ref6}.

QRNGs fill this limitation gap by extracting randomness directly from measuring quantum mechanical phenomena. In this study, we measured the uniform superposition state~\cite{ref7} on a quantum circuit implemented on transmon-based IBM QPUs. Unlike classical uncertainty, which reflects incomplete knowledge of an underlying deterministic system or the fact that solving the system is computationally infeasible, quantum measurements on a QPU are governed intrinsically by Born's probability rule~\cite{ref8}. 
\subsection{Noisy Intermediate-Scale Transmon-based QPUs}
\label{sec:intro_nisq}
A transmon-based qubit found in an IBM QPU is a Josephson junction (energy $E_J$) shunted by a large capacitance (charging energy $E_C$),
with Hamiltonian \eqref{eq:hamiltonian}
\begin{equation}\label{eq:hamiltonian}
H = 4E_C(\hat n-n_g)^2 - E_J\cos\hat\varphi 
\end{equation}
operated at $E_J/E_C\gg 1$, where levels become exponentially insensitive to the offset charge $n_g$~\cite{ref9}. The QPU manufacturers use various techniques to maintain the dynamics in $\mathrm{span}\{\ket0,\ket1\}$; however, like any QPU, this is a Pareto optimization problem, where conflicting readout, control, connectivity, crosstalk, and decoherence related parameters are periodically calibrated to a Pareto frontier. 

For the use case presented in this work, it is more insightful to approach the qubit as an open quantum system. Here we present an approximative, but still very practical approach for predicting the skew in Born rule for a qubit introduced by the reservoir interaction, using the reported calibration parameters, and a few test runs for the unreported ones. Consider the system as being weakly coupled to a broadband, memoryless environment. This gives Gorini--Kossakowski--Sudarshan--Lindblad (GKSL) equation~\cite{ref10}:
\begin{subequations}
\begin{align}
  &\dot\rho = -\frac{i}{\hbar}[H,\rho]
  + \Bigl(\gamma_\downarrow\D[\sigma_-]
  + \gamma_\uparrow\D[\sigma_+]
  + \frac{\gamma_\varphi}{2}\D[\sigma_z]\Bigr)\rho ,\\
  &\D[L]\rho = L\rho L^\dagger - \frac{1}{2}\{L^\dagger L,\rho\},
\end{align}
\label{eq:gksl}
\end{subequations}
where $\gamma_\downarrow$, $\gamma_\uparrow$, and $\gamma_\varphi$ stand for the energy relaxation ($|1\rangle$ to $|0\rangle$), excitation ($|0\rangle$ to $|1\rangle$), and pure dephasing rates, respectively. These three rates can be fixed by two calibration numbers only, since for a \SI{5}{\giga\hertz} qubit at the base temperature of a dilution refrigerator, the thermal excited-state population $p_{\rm th}$ would be negligible. 

IBM processors implement single-qubit gates from $\{R_z(\lambda),\sqrt X, X\}$, and a native two-qubit gate (such as \texttt{CZ} on \texttt{ibm\_fez}). $R_z$ is a ``virtual'' gate: a change of the phase $\phi$ of all later pulses, taking no time and introducing no error. The Hadamard gate is compiled as shown in Fig.~\ref{fig:circuit}. 

IBM reports the gate quality as the randomized-benchmarking error per gate $\rsx$. In our sample from a run with 16 selected qubits in a single QPU, the coherence-limited error $r_{\rm coh}$ lies between \num{5.5e-5} and \num{3.7e-4}, while the reported $\rsx$ is $0.7$ to $30$ times $r_{\rm coh}$ (median $3.1$). We observe that on most qubits the larger part of the gate error is \emph{not} captured by $\Tone$ and $\Ttwo$ alone, and has to be modeled separately: a unitary error is unwanted extra rotation by an angle $\theta_e$ about any axis. An error probability of $10^{-3}$ leads to a rotation error of \SI{77}{\milli\radian} ($4.4^\circ$). Randomized benchmarking does not tell us how $\rsx$ is split between the stochastic part, the coherent part, and leakage, so we will approximate the rotation-angle error $\delta\theta$ of the pulse as an unknown confined to $|\delta\theta|\le\theta_{\max}(\rsx)$.

The qubit is read out through a resonator that is dispersively coupled. The resonator frequency depends on the qubit state, a probe tone acquires a state-dependent phase, and the integrated signal is thresholded into a bit. Standard calibration data from IBM gives only the average $\varepsilon = \tfrac12(\edu+\eud)$, where $\edu$ and $\eud$ are the $0\!\to\!1$ and $1\!\to\!0$ readout error probabilities. The \emph{difference} is important for this particular application, and whenever $\edu$ and $\eud$ are exposed independently by the backend, they should be included in the model. When not available, this can be approximated by modeling the relaxation of a qubit during measurement using $1-e^{-\tm/\Tone}$. 

Solving \eqref{eq:gksl} to first order in $\gamma_{1,2}\tg$, adding a rotation-angle error $\delta\theta$ and the readout map, the predicted balance offset, $b$ becomes
\begin{equation}\label{eq:master}
    b=(1-2\varepsilon)\!\Bigl[
   \underbrace{\tfrac{\tg}{2\pi}\bigl(\tfrac{1}{\Tone}+\tfrac{1}{\Ttwo}\bigr)}_{b_{\rm gate}}
   -\underbrace{\tfrac{1}{2}\sin\delta\theta}_{b_{\rm coh}}\Bigr]
   +\underbrace{\tfrac{1}{2}(\eud-\edu)}_{b_{\rm RO}},
\end{equation}
where $\tg$ and $\tm$ are the gate and readout durations, $\gamma_{1,2} = 1/\Tone,\,1/\Ttwo$, $b_{\rm gate}$ models decoherence during the gate operation; $b_{\rm coh}$ models the rotation-angle error and $b_{\rm RO}$ models the readout asymmetry. The ratio of the two relaxation-driven terms is fixed by the two durations alone, so the basic model already provides the insight that on this processor the readout, not the gate, is where $\Tone$ biases the coin. It is worth noting that the readout reported in the sample run we use in the model is rather long (\SI{1.66}{\micro\second} vs the typical \SIrange{100}{500}{\nano\second} for superconducting qubits).

When the model is applied to data from the sample run, we see that the envelope between the best and worst performing qubit in the whole 16 active qubit circuit is 5 to 60 times wider than the expected offset. The best performing qubit has $|b|\le2.3\,\%$ ($1.8\,\%$ from $b_{\rm gate}$ and $b_{\rm coh}$, $0.5\,\%$ from readout), and worst has $|b|\le12.1\,\%$, almost entirely from its $9.8\,\%$ readout error. 

The insight the model tells us is that not every qubit on QPU is best suited for the task at hand all the time, but at least, the ones that should best suit the task can be predicted from exposed and periodically updated calibration data with an approximative but cheap numerical calculation. If the basic model does not suffice, it can be improved as needed at the cost of computational complexity. It is also worth noting that even with the worst-case control-qubit calibration we have observed throughout our experiments, the hybrid output is able to satisfy the RNG validation criteria thanks to the addition of the chaotic map layer, and the residual bias in the seed is suppressed in practice.

\subsection{Role of Deterministic Chaos and Hybrid System Approach}
\label{sec:intro_chaos}
Chaotic systems are deterministic systems that are well-known for their ultra-sensitive nature to initial conditions~\cite{ref12}. Guessing or obtaining the initial condition by an investigation of outputs is a computationally hard problem. The main goal of the approach is to fill the gaps or cover the weaknesses of applications on a QPU and chaotic systems as follows:
\begin{itemize}
    \item \textbf{Quantum seeds to subvert chaotic determinism:} The QPU layer supplies fresh, physically unpredictable $128$-byte ($1024$-bit) quantum seeds as initial states to the chaotic map, preventing an adversary from reproducing trajectories. 
    \item \textbf{Chaotic expansion to solve the QPU generation speed barrier and hardware biases:} Evolving four coupled nonlinear state variables $(X, Y, Z, W)$ over $4096$ iterations applied on the QPU-based initial states whitens residual hardware biases and amplifies each $1\,\mathrm{MiB}$ raw QPU output by $32\times$ into $32\,\mathrm{MiB}$ of hybrid output of KURNAZ-32.
\end{itemize}

After designing and realizing KURNAZ-32, the next and most important step is validating the source against internationally vetted standards. The next section covers the security measurement for validating KURNAZ-32 and the cryptographic evaluation of quantum layer outputs.
\subsection{Cryptographic Validation Strategy}
\label{sec:intro_nist}
The unpredictability of the random sequences can be estimated by entropy estimators provided in NIST SP~800-90B~\cite{ref6}. Higher entropy estimation implies higher unpredictability. Furthermore, the noise source types can be classified as independent and identically distributed (IID) or non-IID, and we claim and show in Sec.~\ref{sec:res_chaos} that KURNAZ-32 is an IID source providing random sequences with high entropy levels according to NIST SP~800-90B. However, the term \textit{high security} we used earlier requires additional measurements, such as statistical randomness evaluation provided in NIST SP~800-22 Rev.~1a~\cite{ref11}. To support our claims, we utilized two National Institute of Standards and Technology (NIST) standards provided as follows:
\begin{enumerate}
    \item \textbf{NIST SP~800-90B~\cite{ref6}:} This research used two validation steps from this standard in the following order: first, IID claim validation; second, entropy estimation on raw data from each pure QPU and KURNAZ-32 output bitstreams. The sample size was set to $1\,\mathrm{MiB}$, the minimum threshold by the validation standard.
    \begin{itemize}
        \item The IID assumption is tested at a significance level of $\alpha = 0.001$ with permutation tests and chi-square tests provided in Table~\ref{tab:iid_test_results_hybrid}. IID test results showed that two of the four pure quantum layer outputs were not IID, but the statistics support the IID assumptions on the random numbers generated by KURNAZ-32.
        \item The entropy estimation phase branches into two cases. If the source is IID, then the entropy estimation process requires only \textit{Most Common Value Estimation (MCV)}. Otherwise, the standard proposes 10 tests, three of which apply only to binary outputs, and the entropy is assumed to be the minimum of all estimators (Min-Entropy). Because the raw quantum data were found to follow a non-IID track, we estimated entropy using the Min-Entropy measurement. For the IID KURNAZ-32 entropy estimation trial, we used the MCV estimator. We provided the full entropy estimation tests on raw quantum data and KURNAZ-32 in Table~\ref{tab:nist_sp_family}. The estimation trials indicate that the KURNAZ-32 outputs attained near full entropy while the raw quantum layer sequences stayed slightly above 7/8 (around $7.34/8$).
    \end{itemize}
    \item \textbf{NIST SP~800-22 Rev.~1a~\cite{ref11}:} NIST SP~800-22 Rev.~1a was published to compare generated random numbers against ideal random behavior. This validation suite consists of 15 test packages that evaluate outputs from RNGs. The randomness tests showed that the combined raw quantum layer stream was weaker than KURNAZ-32 outputs, as shown in Table~\ref{tab:nist_sp_family}.
    \end{enumerate}

Developing KURNAZ-32---a hybrid quantum and chaotic RNG that serves as an IID source generating high entropy with an acceptable output rate---requires an interdisciplinary approach grounded in quantum physics, chaos theory, and cryptography. Therefore, the next section discusses the fundamental components that bring these fields together.

\section{Methodology}
\label{sec:methodology}
In the development timeline of KURNAZ-32, our aim is to utilize true randomness of quantum mechanics to ensure raw data security and combine it with a chaotic system that can increase the random number generation rate and improve IID entropy estimation by whitening the biases coming from QPU hardware.

Our approach consists of two main layers. The first is quantum random number generation via measuring Hadamard gates applied to the ground states. The second step is to insert 128-byte chunks into the 4-dimensional chaotic map as seed vectors. In each of the 4096 iterations, the scaled product of the four state variables was extracted as the random number sequence of KURNAZ-32. This section presents each layer of  KURNAZ-32.

\subsection{Quantum Random Number Generation Layer}
\label{sec:metric_gates}
\begin{figure}[t]
\centering
\includegraphics[width=1\linewidth]{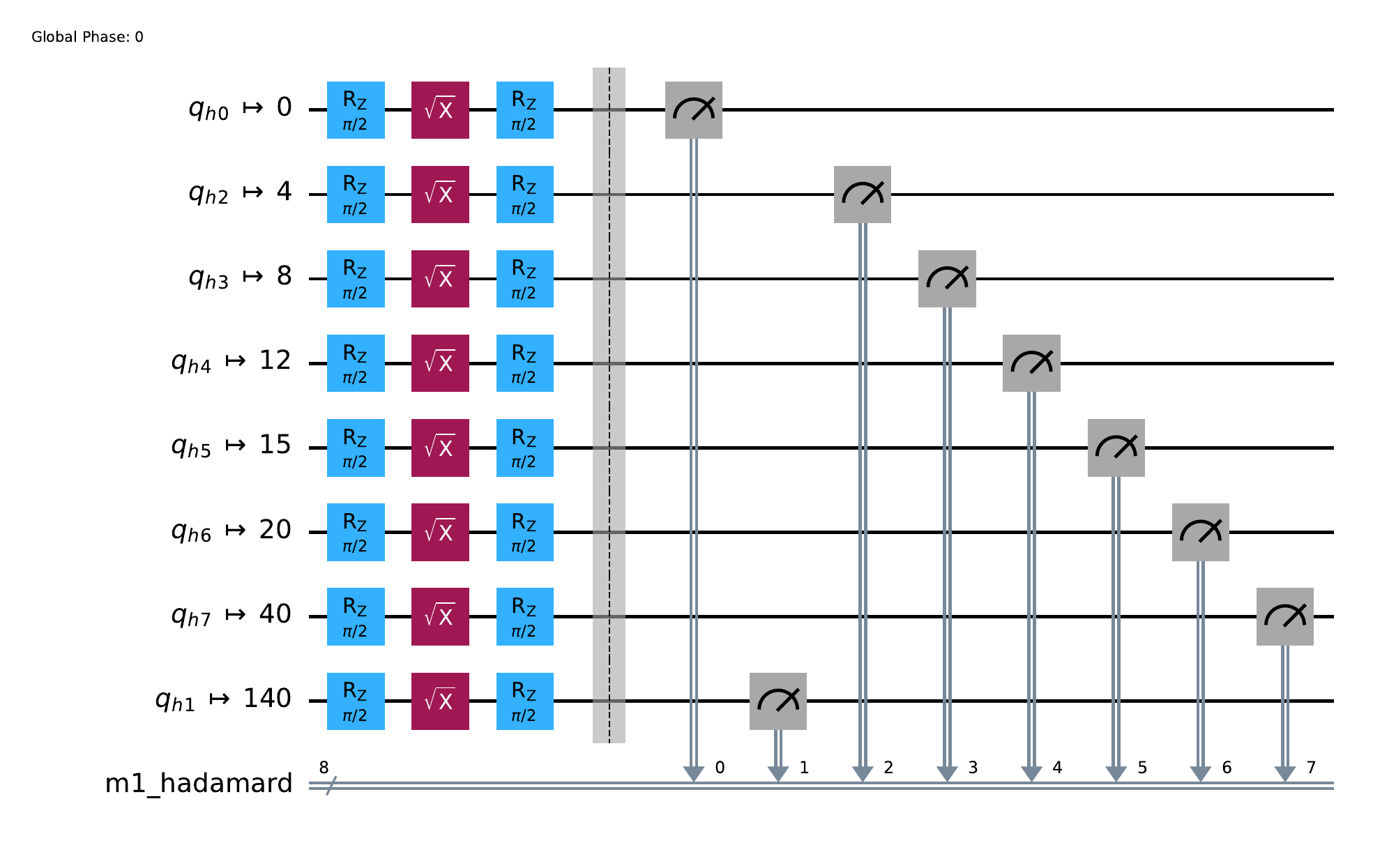}
\caption{Physical quantum circuit used for seed generation on \texttt{ibm\_fez} (Hadamard gates compiled as $R_z(\pi/2)\text{--}\sqrt{X}\text{--}R_z(\pi/2)$ across eight isolated control qubits; entangling pair readouts are excluded).}
\label{fig:circuit}
\end{figure}

A single qubit is a two-level quantum system whose state vector is in a 2-dimensional complex Hilbert space $\mathbb{C}^2$~\cite{ref7}, spanned by the orthonormal basis states. To construct a quantum circuit that generates random numbers based on quantum mechanics, the system requires two components:
\begin{enumerate}
    \item Initialize the quantum circuit with $n$-qubit ground state system $\lvert 0\rangle^{\otimes n}$.
    \item Apply $n$ Hadamard gates to the ground qubits $H^{\otimes n}\lvert 0\rangle^{\otimes n}$ since the Hadamard gate maps the ground state into a superposition state that can be measured as $\lvert 0\rangle$ or $\lvert 1\rangle$ with equal probabilities~\cite{ref7}. The Hadamard gate is compiled as a sequence of $R_z(\pi/2)$, $\sqrt{X}$, and $R_z(\pi/2)$ gates in the IBM QPU~\cite{ref13} as shown in Fig.~\ref{fig:circuit}.
\end{enumerate}

The physical circuit was designed to run two separate experiments in parallel, 8 copies of Hadamard gates and CNOT gates with two separate measurements, to maximize QPU budget efficiency, whereas this work relies solely on single-qubit Hadamard measurement outcomes. The quantum circuit was designed and executed with the following configurations:
\begin{enumerate}
    \item \textbf{Number of Active Qubits:} 16 physical qubits arranged as 8 spatially isolated pairs (8 Hadamard control qubits and 8 target qubits) separated by at least one passive space.
    \item \textbf{Number of Shots:} $1{,}048{,}576$ single-shot executions per sample (collected in $10$ batches of $100{,}000$ shots plus a final batch of $48{,}576$ shots) across $4$ independent samples of size $1\,\mathrm{MiB}$.
    \item \textbf{Measurement:} Two disjoint classical registers recording single-shot outcomes; only the 8-bit Hadamard register was extracted for this study.
    \item \textbf{Transpilation \& Routing:} Fixed physical qubit mapping with direct nearest-neighbor coupling to reduce crosstalk errors (depth $8$, $72$ 1Q gates, $8$ \texttt{CZ} gates).
    \item \textbf{Raw Bitstream Formatting:} The 8 control bits per shot are directly packed into raw 8-bit bytes.
\end{enumerate}

The quantum circuit part that was used for KURNAZ-32 is provided as in Fig.~\ref{fig:circuit}, but the whole circuit can be found at \url{https://github.com/hoguneyi/KURNAZ-32}.

\begin{figure}[t]
\centering
\includegraphics[width=1\linewidth]{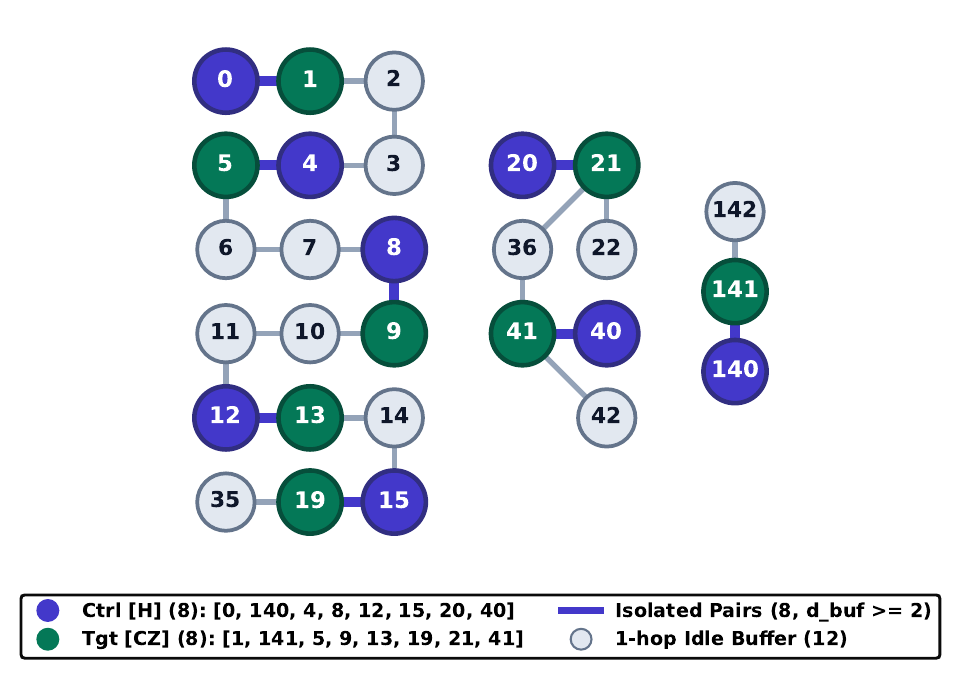}
\caption{Physical topology in the experiment (16 active qubits in eight spatially separated pairs; only active qubits and direct neighbors are shown).}
\label{fig:chunkcircuit}
\end{figure}

Operating multiple two-qubit Hadamard--CNOT entangling circuits simultaneously on a superconducting chip carries microwave and readout crosstalk error risks between neighbor qubits. In the quantum circuit realization, each physical qubit pair per Hadamard--CNOT combination was directly connected without SWAP overhead, but separate Hadamard--CNOT combinations do not share common physical qubits. For illustration, the physical-qubit circuit topology across 4 runs is given in Fig.~\ref{fig:chunkcircuit}. For visual clarity, only the active physical qubits and their directly coupled neighbors are shown rather than the full heavy-hex processor topology.
Each round produces $1\,\mathrm{MiB}$ ($1{,}048{,}576$ shots) for statistical evaluation~\cite{ref6}. The hardware conditions and circuit logging included calibration refresh timestamps, software stack versions, initial transpilation and queue/execution resource utilization, batch job IDs, active physical qubit mappings, compiled circuit metrics (depth, gate counts, and zero-\texttt{SWAP} verification), per-qubit and mean $T_1$, $T_2$, readout error, and 1Q/2Q gate error rates (summarized as $\mathrm{Min}$, $\mathrm{Max}$, and $\mathrm{Mean} \pm \mathrm{SE}$), as well as bit distributions ($P(1)$, bias $|P(1)-0.5|$, and correlations).

As detailed in Sec.~\ref{sec:res_chaos}, when we collected a Hadamard gate measurement sample of size $1\,\mathrm{MiB}$ from the quantum circuit, we performed IID tests on the sample and observed that the IID claim failed based on the Goodness-of-Fit test in two of the four samples. Following the classification of the source as non-IID, a non-IID entropy estimation analysis was conducted on the sample and the results were provided in Table~\ref{tab:nist_sp_family}. Since the sample was saved as bytes, Compression, Collision and Markov estimation tests were omitted, and Min-Entropy was estimated from $t$-Tuple estimator at $7.330141$. The entropy estimation results indicate that if the random numbers obtained from Hadamard gate measurements are used directly to generate 256-bit keys, the effective security level is reduced by approximately $21.44$ bits. The mathematical justification relies on the Min-Entropy approach in NIST SP~800-90B~\cite{ref6}: a 32-byte (256-bit) key generated with the entropy level of 7.330141 bits/byte provides an effective security level of approximately 234.56 bits, corresponding to a security reduction of 21.44 bits.

This reduction can give adversaries a statistical advantage when guessing the secret key. To mitigate this vulnerability and increase the entropy estimation results, this study focused on chaotic systems driven by deterministic chaos theory to whiten the biases of the random numbers obtained from a quantum system. The next section gives the basics of chaotic systems and details the chaotic layer of KURNAZ-32.

\subsection{Chaotic Expansion Layer}
\label{sec:metric_chaos_expansion}
Chaotic systems are known for their high sensitivity to their initial conditions~\cite{ref12}. They are deterministic systems; however, without full knowledge of the initial conditions, it is computationally hard to solve the system dynamics and obtain future or past data. For the final hybrid random number production state, the chaotic system was constructed as a 4-dimensional trigonometric map.

First, the random sequences extracted from the quantum phase were processed to produce the initial conditions for the chaotic layer of KURNAZ-32. Specifically, the quantum sequence was partitioned into $8192$ non-overlapping $128$-byte data blocks ($\mathrm{chunk}_i$, $i \in \{0, \dots, 8191\}$), each subdivided into four $32$-byte slices. Then, each $32$-byte slice was normalized to $[0, 1]$ by dividing its unsigned integer value by $2^{256} - 1$. 

The next step was to find the optimal decimal scaling depth $k$ at which random sequences were extracted from the floating-point chaotic trajectories. Since IEEE~754 double-precision arithmetic enables computing with $53\,\mathrm{bits}$~\cite{ref14}, which corresponds to nearly $16$ decimals, we evaluated byte uniformity ($\chi^2$) and absolute lag-1 autocorrelation $|r_1| = \big|\mathrm{corr}(B_n, B_{n+1})\big|$ across $k \in \{1, \dots, 16\}$ for 8192 initial values from the \texttt{Hadamard001} sample.

\begin{figure}[t]
    \centering
    \includegraphics[width=1\linewidth]{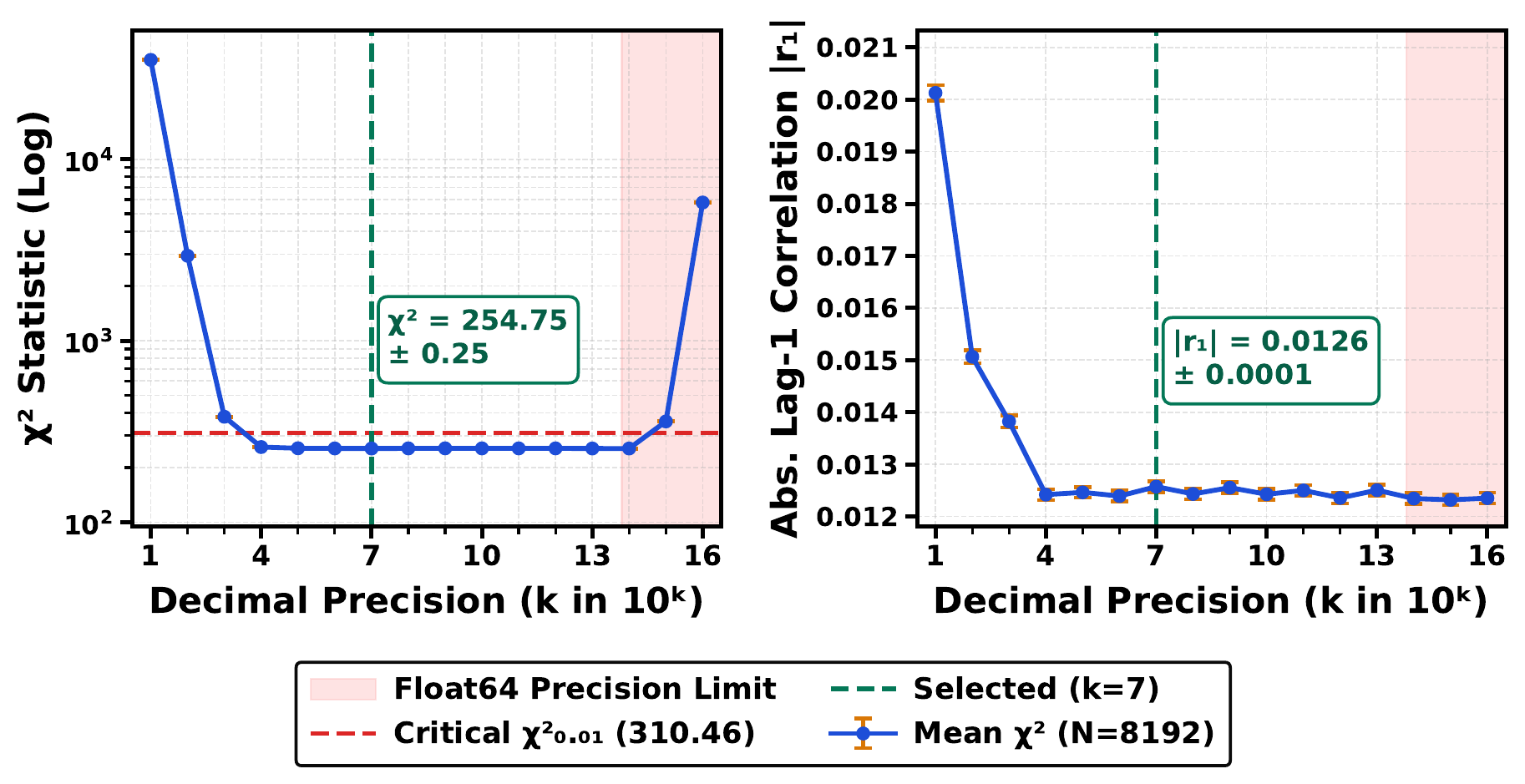}
    \caption{Decimal scaling sensitivity across $k \in \{1, \dots, 16\}$ ($8192 \times 128\,\mathrm{bytes}$ from \texttt{Hadamard001}) up to the IEEE~754 precision limit.}
    \label{fig:decimal_channel}
\end{figure}

Fig.~\ref{fig:decimal_channel} illustrates that an insufficient decimal scaling range introduces severe bias and sequential linear dependence ($\chi^2 > 396$, $|r_1| > 1.38 \times 10^{-2}$) for $k \le 3$. However, for $k=4$ to $k=14$, $\chi^2$ remains below the critical threshold $\chi^2_{0.01} = 310.46$ ($255$ degrees of freedom). Specifically, we selected $k = 7$ because it is below the $\chi^2_{0.01}$ threshold at $\chi^2=254.75\pm0.25$ with per-block mean lag-1 autocorrelation $0.0126\pm0.0001$, confirming negligible linear dependence between consecutive bytes. Even if other choices in that interval had slightly better individual $\chi^2$ or $|r_1|$ statistics, we selected $k = 7$ as the most balanced operating point, since it maintains one of the lowest worst-case lag-1 autocorrelations while attaining the lowest $\chi^2$ standard error ($\pm0.25$) among individual blocks.

For each $128$-byte block $\mathrm{chunk}_i$ ($i \in \{0, 1, \dots, 8191\}$) and component $j \in \{0, 1, 2, 3\}$, the initial vector $(X_0, Y_0, Z_0, W_0)$ is computed as in \eqref{eq:init_vec}:
\begin{equation}
S_{j,0} = \frac{\mathrm{int}(\mathrm{chunk}_i[32j : 32(j+1)])}{2^{256}-1}, \label{eq:init_vec}
\end{equation}
where $(S_0, S_1, S_2, S_3) = (X, Y, Z, W)$ and $\mathrm{int}(\cdot)$ interprets the $32$-byte slice as an unsigned $256$-bit integer. After the initial condition production, the trajectories of the initial seed block were obtained  across $E = 4096$ sequential iterations using control parameters $(a, b, c, d) = (3.14, 2.71, 4.12, 3.58)$ recursively as in \eqref{eq:chaos_x}--\eqref{eq:chaos_w}:
\begin{subequations}
\begin{align}
X_{n+1} &= \sin(aY_n) + c\cos(aX_n) + \sin(Z_nW_n), \label{eq:chaos_x} \\
Y_{n+1} &= \sin(bX_n) + d\cos(bY_n) + \cos(X_nW_n), \label{eq:chaos_y} \\
Z_{n+1} &= \sin(X_{n+1}W_n) + \cos(Y_{n+1}Z_n), \label{eq:chaos_z} \\
W_{n+1} &= \cos(X_{n+1}Y_{n+1}) + \sin(Z_{n+1}W_n). \label{eq:chaos_w}
\end{align}
\end{subequations}

At each iteration $n \in \{0, \dots, 4095\}$, one output byte $B_n \in \{0, \dots, 255\}$ is extracted per seed block:
\begin{equation}\label{eq:finalchaoticoutput}
B_n = \left\lfloor \big|X_{n+1} Y_{n+1} Z_{n+1} W_{n+1}\big| \times 10^7 \right\rfloor \bmod 256.
\end{equation}
Since each $128$-byte quantum seed block produces $4096$ bytes, this achieves a $32\times$ expansion ratio in the random number production rate: a $1\,\mathrm{MiB}$ random sequence from the quantum source is extended to $32\,\mathrm{MiB}$. A crucial configuration of this phase is that each initial seed extracted from the quantum source is freshly selected for every new chaotic map operation to eliminate sequence repetition due to the deterministic nature of the chaotic system. To analyze the chaotic layer's behavior, we examined how the chaotic map's outputs change under a seed from \texttt{Hadamard001} and its copy perturbed by $\delta=10^{-12}$ in the first component. 

\begin{figure}[t]
\centering
\includegraphics[width=1\linewidth]{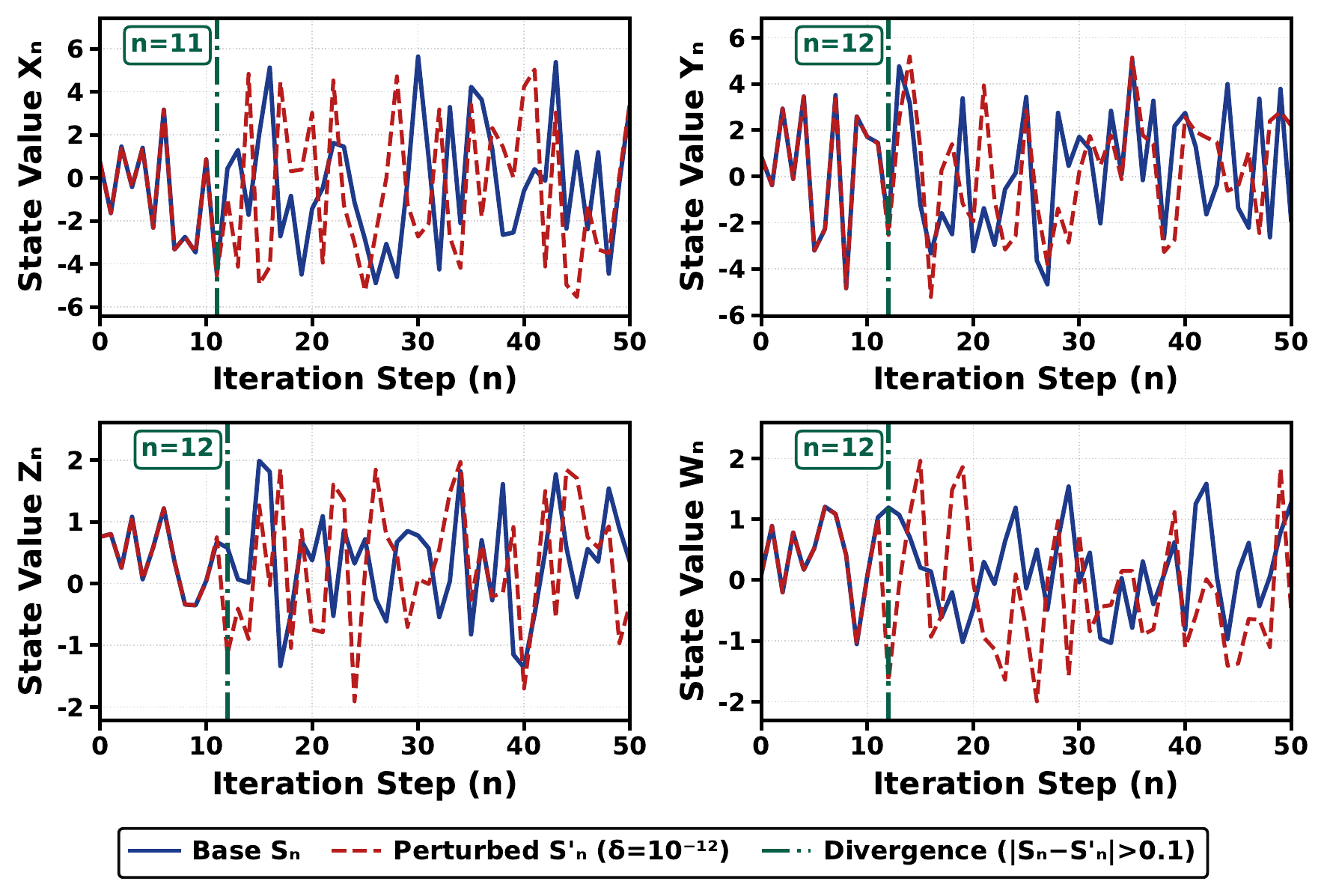}
\caption{4D chaotic state trajectories ($X,\,Y,\,Z$, and $W$) from \texttt{Hadamard001} under an initial perturbation $X'_0 = X_0 + \delta$ ($\delta = 10^{-12}$), diverging past $|S_n - S'_n| > 0.1$ at $n = 11$ for $X$, and at $n = 12$ for $Y$, $Z$, and $W$.}
\label{fig:chaotic_trajectories}
\end{figure}

Fig.~\ref{fig:chaotic_trajectories} illustrates that the perturbed version rapidly diverged from the original seed components after a small number of iterations. Specifically, the seed components cross the divergence threshold, $|S_n - S'_n| > 0.1$ at $n = 11$ for $X$, and $n = 12$ for $Y$, $Z$, and $W$.
After validating chaotic behavior, we integrated the chaotic map into the random number generation scheme. Cryptographic validation was essential for the proposed hybrid system KURNAZ-32, and we used the random number generation standards: NIST SP~800-90B~\cite{ref6} and NIST SP~800-22 Rev.~1a~\cite{ref11}.

\section{NIST SP~800-90B, SP~800-22 Rev.~1a Evaluations, and Hardware Metrics of the Quantum Layer and KURNAZ-32}
\label{sec:res_chaos}
The quantum circuit generates seeds of size $1\,\mathrm{MiB}$ per run. Afterward, KURNAZ-32 uses these initial seeds to produce random sequences of size $32\,\mathrm{MiB}$ in each run. Because of the project budget limitations on QPU utilization, we took 4 samples from each layer for the cryptographic analyses. NIST SP~800-90B analyses were intended to be applied to $1\,\mathrm{MiB}$ of data. The quantum layer outputs were already $1\,\mathrm{MiB}$ in size, but KURNAZ-32 produced $32\,\mathrm{MiB}$ sequences, so each KURNAZ-32 output was then divided into 32 samples of $1\,\mathrm{MiB}$ chunks (128 chunks in total). We then performed the first analysis: source-type classification (IID or non-IID). As shown in Table~\ref{tab:iid_test_results_hybrid}, two of the four quantum layer samples failed the Goodness-of-Fit test; therefore, following NIST SP~800-90B, the raw quantum layer was treated as a non-IID source, whereas KURNAZ-32 satisfied the IID criteria in $125/128$ chunks (three failures in three distinct chunks). A sensitive track decision on the quantum layer can be done with more quantum layer samples.
\begin{table}[t]
\caption{IID Decision Test Pass Rates Across 4 Runs (Quantum Layer: $4 \times 1\text{ MiB}$; KURNAZ-32: $128 \times 1\text{ MiB}$ Chunks)\label{tab:iid_test_results_hybrid}}
\centering
\scriptsize
\setlength{\tabcolsep}{4pt}
\begin{tabular}{|l||c|c|}
\hline
\textbf{NIST SP 800-90B IID Tests} & \textbf{Quantum Layer} & \textbf{KURNAZ-32} \\ \hline\hline
Excursion Test Statistic & $4/4$ & $128/128$ \\ \hline
Number of Directional Runs & $4/4$ & $128/128$ \\ \hline
Length of Directional Runs & $4/4$ & $128/128$ \\ \hline
Number of Increases and Decreases & $4/4$ & $128/128$ \\ \hline
Number of Runs Based on the Median & $4/4$ & $127/128$ \\ \hline
Length of Runs Based on Median & $4/4$ & $128/128$ \\ \hline
Average Collision Test Statistic & $4/4$ & $128/128$ \\ \hline
Maximum Collision Test Statistic & $4/4$ & $127/128$ \\ \hline
Periodicity Test $p=(1,2,8,16,32)$ & $4/4$ & $128/128$ \\ \hline
Covariance Test $p=(1,2,8,16,32)$ & $4/4$ & $128/128$ \\ \hline
Compression Test Statistic & $4/4$ & $128/128$ \\ \hline
Independence of Variables & $4/4$ & $127/128$ \\ \hline
Goodness-of-Fit & $2/4$ & $128/128$ \\ \hline
LRS Test ($\Pr(X \ge 1)$) & $4/4$ & $128/128$ \\ \hline
\end{tabular}
\end{table}

The next step was the entropy estimation. The entropy estimation of the non-IID quantum layer was done with Min-Entropy estimation, defined as the minimum of the seven estimates. For KURNAZ-32, MCV estimation was assumed sufficient because its source type was recognized as IID. The quantum layer provided a sample mean entropy of $7.3396\pm0.0055$ bits/byte, which is above 7/8 but below full entropy. Conversely, KURNAZ-32 provided an MCV entropy estimation trial sample mean of $7.8811\pm0.0008$ bits/byte across all $128$ chunks ($125/128$ passed IID tests). Following the entropy estimation assessment, the final validation step was to evaluate both the concatenated Quantum Layer ($4\text{ MiB}$, comprising $33$ bitstreams of $10^{6}$ bits) and the $4$ KURNAZ-32 outputs ($32\text{ MiB}$ each, comprising $268$ bitstreams of $10^{6}$ bits per sample) against ideal randomness using NIST SP~800-22 Rev.~1a. For this purpose, the official NIST Statistical Test Suite (STS~2.1.2) was utilized at a significance level of $\alpha = 0.01$. Passing the validation requires a uniformity $p\text{-value}_{T} \ge 0.0001$ and a minimum pass proportion of $260/268$ ($97.0\%$) per $32\,\mathrm{MiB}$ sample for KURNAZ-32 and $30/33$, $90.9\%$ for the combined quantum layer.

As shown in Table~\ref{tab:nist_sp_family}, KURNAZ-32 passed $751/752$ ($99.87\%$) statistical sub-tests across the $4$ samples, where the $p_T$ values are pooled across all $4$ samples ($4 \times m$ values per test family, with $m=148$ for Non-Overlapping Template, $m=2$ for Serial and Cumulative Sums, $m=8$ for Random Excursions, $m=18$ for Random Excursions Variant, and $m=1$ otherwise) and summarized using the minimum, maximum, and $\text{Mean} \pm \text{SE}$ values alongside the pooled pass rates; only a single Non-Overlapping Template sub-test in \texttt{Hadamard003} yielded $259/268$ (one sequence below the approximate $260/268$ threshold), with uniform $p_T = 0.6930$.

On the other hand, the pure quantum layer could not pass the randomness tests because it failed Frequency, Block Frequency, Cumulative Sums, Runs, Longest Run, Non-Overlapping Template ($69/148$ sub-tests failed: $68$ with $p_T = 0.0000$ and failed proportion, one with $p_T = 0.3242$ and $29/33$), Overlapping Template, Approximate Entropy, and Serial (first sub-test; the second passed with $p_T = 0.7061$, $32/33$) with $p_T = 0.0000$, while Random Excursions and Random Excursions Variant could not be evaluated as the residual hardware bias prevented the random-walk cumulative sums from producing sufficient zero crossings required by NIST SP~800-22 Rev.~1a. The statistical randomness tests indicated that a Hadamard gate measurement implemented on the superconducting QPU in the quantum layer of KURNAZ-32 is not sufficient as an RNG for cryptographic schemes because of technological limitations. Overall, the NIST tests identified KURNAZ-32 as an IID source (in $125/128$ chunks) that produced random number sequences with a sample mean of $7.8811\pm0.0008$ bits/byte.
\begin{table}[t]
\caption{NIST SP Family Test Results Across 4 Samples of Quantum Layer (\texttt{ibm\_fez}, SP~800-90B: $4 \times 1$-MiB; SP~800-22 Rev.~1a: Combined $4$-MiB / $33$ Bitstreams) and \textit{KURNAZ-32} Hybrid RNG (SP~800-90B: $128 \times 1$-MiB; SP~800-22 Rev.~1a: $4 \times 32$-MiB / $1{,}072$ Bitstreams; Entropy in bits/byte)\label{tab:nist_sp_family}}
\centering
\scriptsize
\setlength{\tabcolsep}{2.2pt}
\begin{tabular}{|l||c|c|}
\hline
\multicolumn{3}{|c|}{\textbf{NIST SP Family Tests (4 \texttt{ibm\_fez} Runs)}} \\ \hline\hline
\textbf{NIST SP 800-90B} & \textbf{Quantum Layer} & \textbf{KURNAZ-32} \\ 
\textbf{Entropy Estimators} & \textit{Min / Max} & \textit{Min / Max} \\
 & \textit{Mean $\pm$ SE} & \textit{Mean $\pm$ SE} \\ \hline
MCV & \begin{tabular}[c]{@{}c@{}}$7.6338 / 7.6819$ \\ $7.6630 \pm 0.0105$\end{tabular} & \begin{tabular}[c]{@{}c@{}}$\mathbf{7.8535 / 7.8966}$ \\ $\mathbf{7.8811 \pm 0.0008}$\end{tabular} \\ \hline
t-Tuple & \begin{tabular}[c]{@{}c@{}}$7.3301 / 7.3491$ \\ $7.3396 \pm 0.0055$\end{tabular} & \begin{tabular}[c]{@{}c@{}}$7.2937 / 7.8956$ \\ $7.4699 \pm 0.0185$\end{tabular} \\ \hline
LRS & \begin{tabular}[c]{@{}c@{}}$7.7469 / 7.9350$ \\ $7.8320 \pm 0.0496$\end{tabular} & \begin{tabular}[c]{@{}c@{}}$7.4354 / 7.9497$ \\ $7.8460 \pm 0.0117$\end{tabular} \\ \hline
MultiMCW Pred. & \begin{tabular}[c]{@{}c@{}}$7.8531 / 7.8697$ \\ $7.8617 \pm 0.0042$\end{tabular} & \begin{tabular}[c]{@{}c@{}}$6.6555 / 8.0000$ \\ $7.8920 \pm 0.0222$\end{tabular} \\ \hline
Lag Prediction & \begin{tabular}[c]{@{}c@{}}$7.9111 / 7.9644$ \\ $7.9405 \pm 0.0110$\end{tabular} & \begin{tabular}[c]{@{}c@{}}$6.6556 / 7.9967$ \\ $7.8151 \pm 0.0346$\end{tabular} \\ \hline
MultiMMC Pred. & \begin{tabular}[c]{@{}c@{}}$7.8558 / 7.9138$ \\ $7.8814 \pm 0.0135$\end{tabular} & \begin{tabular}[c]{@{}c@{}}$6.6556 / 7.9909$ \\ $7.8755 \pm 0.0261$\end{tabular} \\ \hline
LZ78Y Prediction & \begin{tabular}[c]{@{}c@{}}$7.8554 / 7.9155$ \\ $7.8818 \pm 0.0139$\end{tabular} & \begin{tabular}[c]{@{}c@{}}$6.6556 / 7.9931$ \\ $7.8754 \pm 0.0261$\end{tabular} \\ \hline
\textbf{Min-Entropy} & \begin{tabular}[c]{@{}c@{}}$\mathbf{7.3301 / 7.3491}$ \\ $\mathbf{7.3396 \pm 0.0055}$\end{tabular} & \begin{tabular}[c]{@{}c@{}}$6.6555 / 7.8956$ \\ $7.3307 \pm 0.0317$\end{tabular} \\\hline
\textbf{NIST SP 800-22} & \textbf{Quantum Layer} & \textbf{KURNAZ-32} \\ 
\textbf{Statistical Tests} & \textit{$p$-value} & \textit{$p$-value: Min / Max (Mean $\pm$ SE)} \\
 & \textit{Pass Rate Status} & \textit{Pass Rate Status} \\ \hline
Frequency (Monobit) & \begin{tabular}[c]{@{}c@{}}$0.0000$ \\ $0.00\%$ \textbf{FAIL}\end{tabular} & \begin{tabular}[c]{@{}c@{}}$0.4094 / 0.7009$ ($0.5843 \pm 0.0671$) \\ $98.69\%$ \textbf{PASS}\end{tabular} \\ \hline
Block Frequency & \begin{tabular}[c]{@{}c@{}}$0.0000$ \\ $0.00\%$ \textbf{FAIL}\end{tabular} & \begin{tabular}[c]{@{}c@{}}$0.0420 / 0.6291$ ($0.2734 \pm 0.1294$) \\ $99.44\%$ \textbf{PASS}\end{tabular} \\ \hline
Runs & \begin{tabular}[c]{@{}c@{}}$0.0000$ \\ $0.00\%$ \textbf{FAIL}\end{tabular} & \begin{tabular}[c]{@{}c@{}}$0.2312 / 0.9391$ ($0.4688 \pm 0.1669$) \\ $98.97\%$ \textbf{PASS}\end{tabular} \\ \hline
Longest-Run-of-Ones & \begin{tabular}[c]{@{}c@{}}$0.0000$ \\ $60.61\%$ \textbf{FAIL}\end{tabular} & \begin{tabular}[c]{@{}c@{}}$0.1925 / 0.7996$ ($0.4450 \pm 0.1340$) \\ $98.51\%$ \textbf{PASS}\end{tabular} \\ \hline
Binary Matrix Rank & \begin{tabular}[c]{@{}c@{}}$0.3242$ \\ $100.00\%$ \textbf{PASS}\end{tabular} & \begin{tabular}[c]{@{}c@{}}$0.0702 / 0.8410$ ($0.3824 \pm 0.1750$) \\ $99.44\%$ \textbf{PASS}\end{tabular} \\ \hline
Discrete Fourier & \begin{tabular}[c]{@{}c@{}}$0.0392$ \\ $100.00\%$ \textbf{PASS}\end{tabular} & \begin{tabular}[c]{@{}c@{}}$0.0499 / 0.9946$ ($0.5871 \pm 0.2038$) \\ $98.60\%$ \textbf{PASS}\end{tabular} \\ \hline
Non-Overlapping Temp. & \begin{tabular}[c]{@{}c@{}}$0.0000 / 0.9320$ \\ $70.41\%$ \textbf{FAIL}\end{tabular} & \begin{tabular}[c]{@{}c@{}}$0.0002 / 0.9974$ ($0.4785 \pm 0.0124$) \\ $98.92\%$ \textbf{PASS}\end{tabular} \\ \hline
Overlapping Template & \begin{tabular}[c]{@{}c@{}}$0.0000$ \\ $9.09\%$ \textbf{FAIL}\end{tabular} & \begin{tabular}[c]{@{}c@{}}$0.2810 / 0.9432$ ($0.6703 \pm 0.1619$) \\ $98.97\%$ \textbf{PASS}\end{tabular} \\ \hline
Maurer's Universal & \begin{tabular}[c]{@{}c@{}}$0.0002$ \\ $93.94\%$ \textbf{PASS}\end{tabular} & \begin{tabular}[c]{@{}c@{}}$0.0848 / 0.9305$ ($0.4172 \pm 0.1866$) \\ $98.51\%$ \textbf{PASS}\end{tabular} \\ \hline
Linear Complexity & \begin{tabular}[c]{@{}c@{}}$0.2757$ \\ $100.00\%$ \textbf{PASS}\end{tabular} & \begin{tabular}[c]{@{}c@{}}$0.3087 / 0.7851$ ($0.5389 \pm 0.0989$) \\ $98.51\%$ \textbf{PASS}\end{tabular} \\ \hline
Serial & \begin{tabular}[c]{@{}c@{}}$0.0000 / 0.7061$ \\ $66.67\%$ \textbf{FAIL}\end{tabular} & \begin{tabular}[c]{@{}c@{}}$0.0091 / 0.5576$ ($0.2947 \pm 0.0817$) \\ $98.88\%$ \textbf{PASS}\end{tabular} \\ \hline
Approximate Entropy & \begin{tabular}[c]{@{}c@{}}$0.0000$ \\ $0.00\%$ \textbf{FAIL}\end{tabular} & \begin{tabular}[c]{@{}c@{}}$0.0538 / 0.6930$ ($0.4933 \pm 0.1483$) \\ $99.44\%$ \textbf{PASS}\end{tabular} \\ \hline
Cumulative Sums & \begin{tabular}[c]{@{}c@{}}$0.0000$ \\ $0.00\%$ \textbf{FAIL}\end{tabular} & \begin{tabular}[c]{@{}c@{}}$0.0343 / 0.7088$ ($0.4436 \pm 0.0887$) \\ $98.88\%$ \textbf{PASS}\end{tabular} \\ \hline
Random Excursions & \begin{tabular}[c]{@{}c@{}}N/A \\ N/A\end{tabular} & \begin{tabular}[c]{@{}c@{}}$0.0288 / 0.9155$ ($0.4457 \pm 0.0477$) \\ $98.98\%$ \textbf{PASS}\end{tabular} \\ \hline
Random Exc. Variant & \begin{tabular}[c]{@{}c@{}}N/A \\ N/A\end{tabular} & \begin{tabular}[c]{@{}c@{}}$0.0267 / 0.9915$ ($0.4620 \pm 0.0343$) \\ $99.03\%$ \textbf{PASS}\end{tabular} \\ \hline
\end{tabular}
\end{table}

The raw data failures in Table~\ref{tab:nist_sp_family} can be attributed to hardware limitations. Two control-qubit calibrations across the quantum computation showed a mean readout error ($1.29\times10^{-2}$), \texttt{SX} error mean ($(7.47\text{ to }5.36)\times10^{-4}$), and $T_1$ and $T_2$ drops of $11.1\,\%$ and $44.2\,\%$. Raw data bias rose to $1.349\times10^{-2}$ in Run~3 and $1.293\times10^{-2}$ in Run~4 (overall range, $(1.255\text{ to }1.349)\times10^{-2}$). KURNAZ-32 stayed at $\chi^2 = 238.07$ to $269.91$ and $|r_1|\le4.33\times10^{-4}$. Wall-clock execution averaged $919.35\pm415.71\,\mathrm{s}$ ($868.19\pm415.43\,\mathrm{s}$ API turnaround and $51.16\,\mathrm{s}$ mean local post-processing).

\section{Conclusion}
\label{sec:conclusion}
Before the AI--Quantum era, history witnessed world-changing shifts driven by advances in classical computing, including encryption failures, weak key security, and even the nonexistence of a secret key. In the AI--Quantum era, some classical methods we believe are secure have become vulnerable in practice or in theory. A significant theoretical vulnerability that cannot currently be exploited in practice is generally enough to reject a system as a standard in cryptography. The exponential enhancements in AI and quantum computation technologies give opportunities to adversaries to increase their threat capabilities. Since keys are the primary components of security in cryptographic applications, increasing both per-byte entropy quality and throughput is the main concern in this new era to supply key demands. This study presents a hybrid quantum--chaotic independent and identically distributed (IID) RNG, KURNAZ-32, generating true randomness from quantum circuits measuring uniform superposition states on QPUs in the first layer, called the quantum layer. Because NISQ-era measurement and gate errors introduce biases into these sequences, we added a chaotic layer to whiten these biases, improve the IID MCV entropy estimate, and increase throughput via a 4D chaotic map. Validation was conducted using NIST SP~800-90B for IID/non-IID assessment and entropy estimation, NIST SP~800-22 Rev.~1a for statistical randomness, and additional experiments on the chaotic layer. KURNAZ-32 passed IID tests in $125/128$ chunks, reached an MCV entropy estimate of $7.8811\pm0.0008$ bits/byte, and passed $751/752$ NIST SP~800-22 Rev.~1a sub-tests. KURNAZ-32 achieved a generation rate of $0.31\,\mathrm{Mbit/s}$ based on API job turnaround ($868.19\pm415.43\,\mathrm{s}$, including cloud queue wait), or $0.29\,\mathrm{Mbit/s}$ including local post-processing overhead ($919.35\pm415.71\,\mathrm{s}$ wall-clock).

In future work, KURNAZ-32 will be realized on QPU--GPU hybrid machines to increase the production rate by running the chaotic layer on a GPU and eliminating queue waiting time. Furthermore, future evaluations will cover dynamic calibration-aware qubit selection to minimize raw hardware bias and larger quantum sample sizes for higher-confident decisions.

\section*{Acknowledgments}
This work was supported by METU BAP. The use of IBM Quantum Open Plan; the views expressed are those of the authors and do not reflect the official policy or position of IBM or the IBM Quantum team. Google Gemini was used to refine author-supplied code for hardware transpilation, system-state logging, and journal formatting of plots and code; no AI tool generated, processed, or modified experimental data, and the authors verified all sources and data for scientific accuracy. Samples, code, and results are available at \url{https://github.com/hoguneyi/KURNAZ-32}.

\section*{Biography Section}
\vspace{11pt}
\vspace{-33pt}
\begin{IEEEbiography}[{\includegraphics[width=1in,height=1.25in,clip,keepaspectratio]{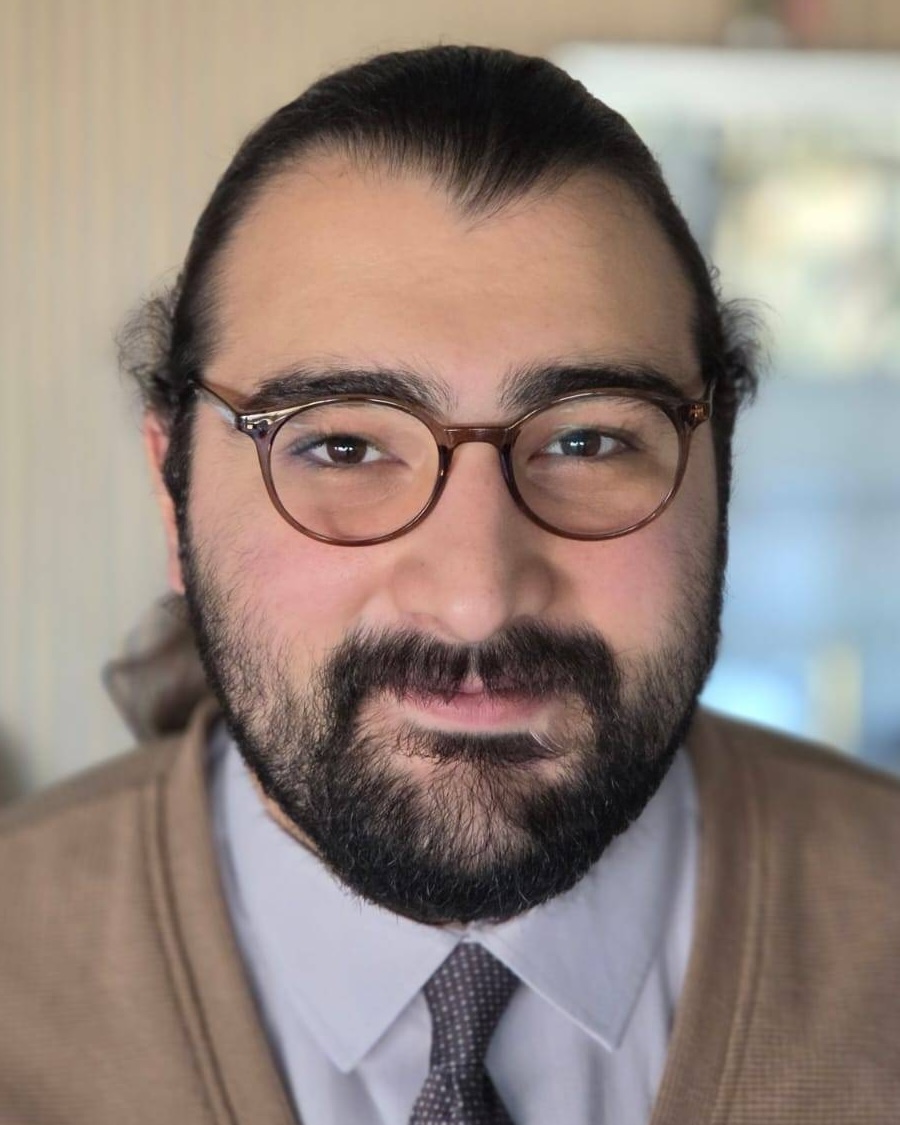}}]{Hakan \"{O}. G\"{u}neyi}
received the B.S. degree in mathematics and the M.S. degree in cryptography from Middle East Technical University (METU), Ankara, T\"{u}rkiye. He is currently a Scientific Project Specialist at METU \.{I}VMER. His research interests include random number generation, quantum computation, and quantum cryptography.
\end{IEEEbiography}
\vspace{-22pt}
\begin{IEEEbiography}[{\includegraphics[width=1in,height=1.25in,clip,keepaspectratio]{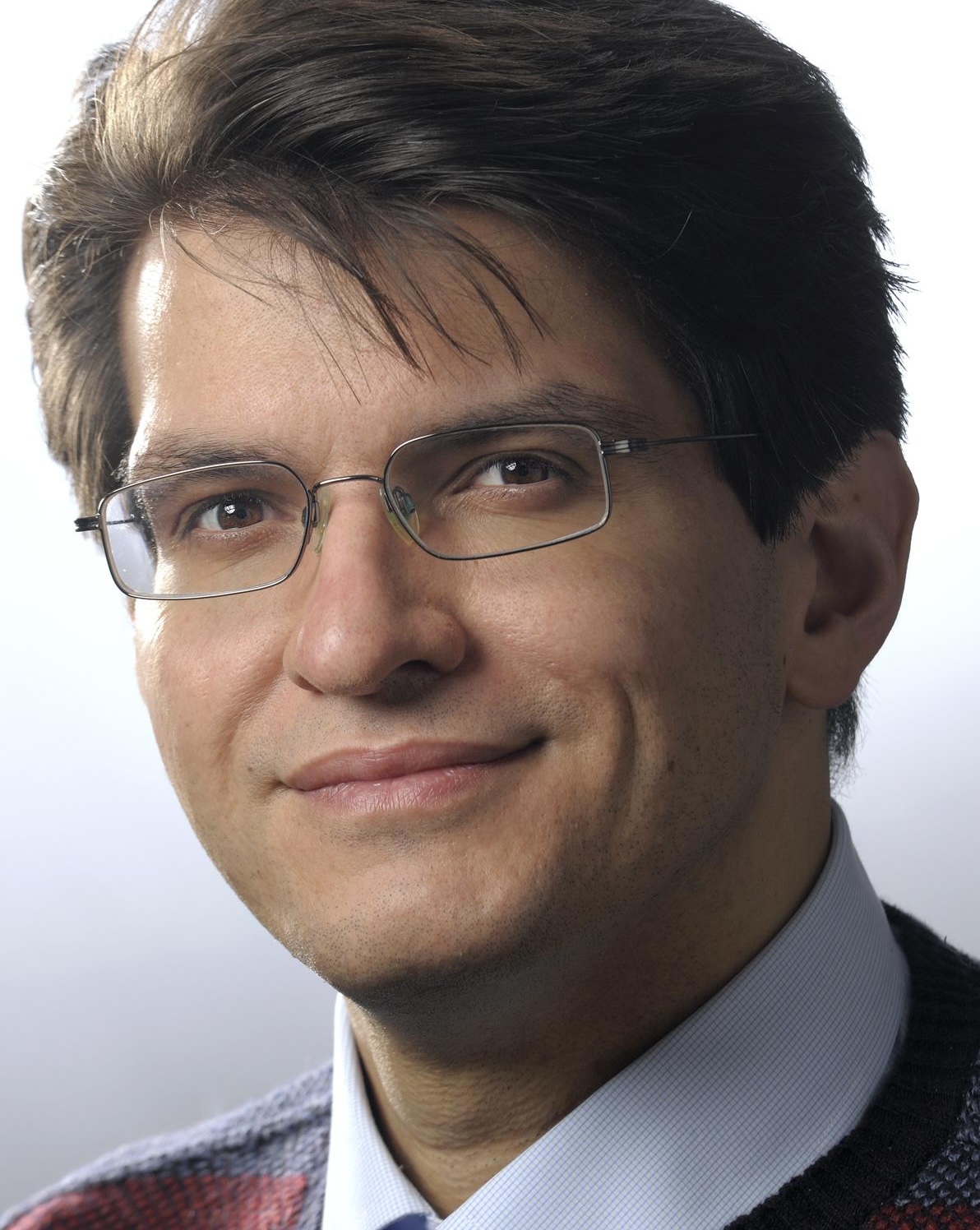}}]{O. Bar\i\c{s} Malc\i o\u{g}lu}
is an Assistant Professor at METU Physics and a Board Member of the Research and Application Center for Space and Accelerating Technologies (METU \.{I}VMER), Middle East Technical University, Ankara, T\"{u}rkiye. His current research interests consist of self-driving methods in computational physics, and application of quantum thermodynamics concepts to quantum computing, chemistry and physics.
\end{IEEEbiography}
\vspace{-22pt}
\begin{IEEEbiography}[{\includegraphics[width=1in,height=1.25in,clip,keepaspectratio]{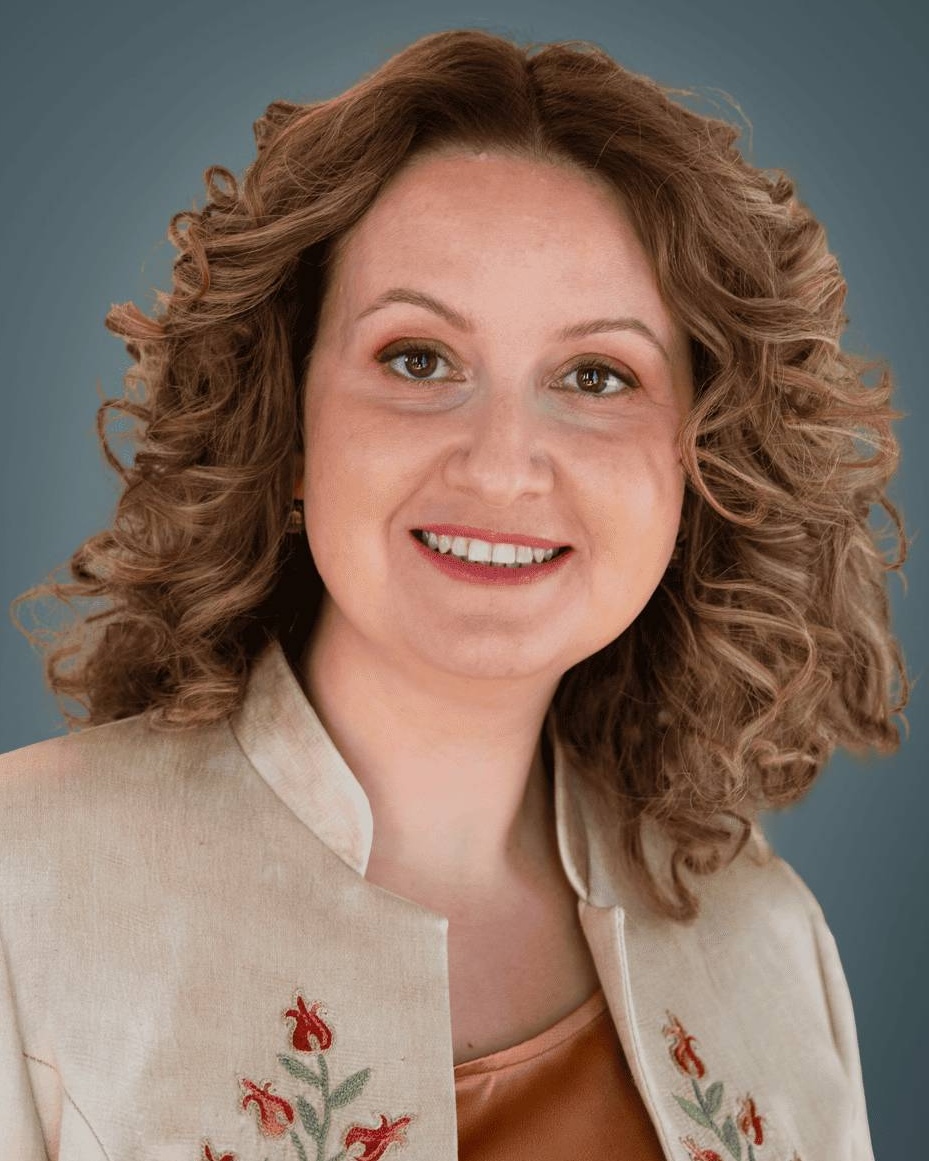}}]{M. Bilge Demirk\"{o}z}
is a Professor at METU Physics and Director of the Research and Application Center for Space and Accelerating Technologies (METU \.{I}VMER), Middle East Technical University, Ankara, T\"{u}rkiye. Her current research focuses on experimental particle physics, radiation detectors, space technologies, and random number generation.
\end{IEEEbiography}
\vspace{11pt}
\vfill
\end{document}